\documentclass[%
 aip,
 amsmath,amssymb,
reprint, onecolumn 
]{revtex4-1}

\usepackage{graphicx}
\usepackage{dcolumn}
\usepackage{bm}

\usepackage[utf8]{inputenc}
\usepackage[T1]{fontenc}
\usepackage{mathptmx}
\usepackage{etoolbox}
\usepackage{amsthm}
\usepackage{tikz}

\makeatletter
\def\@email#1#2{%
 \endgroup
 \patchcmd{\titleblock@produce}
  {\frontmatter@RRAPformat}
  {\frontmatter@RRAPformat{\produce@RRAP{*#1\href{mailto:#2}{#2}}}\frontmatter@RRAPformat}
  {}{}
}%
\makeatother

\newtheorem{theorem}{Theorem}
\newtheorem{lemma}[theorem]{Lemma}
\newtheorem{proposition}[theorem]{Proposition}%
\theoremstyle{remark}

\newcommand{\ue}{\mathrm{e}}
\newcommand{\ui}{\mathrm{i}}
\newcommand{\UI}{\mathrm{I}}

\begin{document}

\preprint{AIP/123-QED}

\title[Do Circulant Graphs Exhibit Quantum Unique Ergodicity?]{Do Circulant Graphs Exhibit Quantum Unique Ergodicity?}
\author{J.M. Harrison}
\email{jon\_harrison@baylor.edu.}
\author{Z. Lei}%
\affiliation{ 
Department of Mathematics, Baylor University, 1410 S. 4th Street, Waco, TX 76706, USA
}%

\author{C. Pruss}
\affiliation{%
Department of Mathematics, University of Texas at Austin, 2515 Speedway, PMA 8.100
Austin, TX 78712, USA
}%




\date{\today}

\begin{abstract}
A graph analog of quantum unique ergodicity was proved for Cayley graphs of quasirandom groups by Magee, Thomas and Zhao \cite{MTZ23}.  They show that for large graphs there exist orthonormal bases of eigenvectors of the adjacency matrix such that quantum probability measures of all basis vectors put approximately the correct proportion of their mass on subsets of the vertices that are not too small.  We investigate this property for Cayley graphs of cyclic groups (circulant graphs).   For  circulant graphs there exist orthonormal bases whose basis vectors are perfectly equidistributed.  However, there are no sequences of real orthonormal bases where all sequences of basis vectors equidistribute.  This differs from the results obtained for the Cayley graphs of quasirandom groups where the addition of the requirement that the bases be real only increased the complexity of the proof.  Our results suggest a discrete definition of Quantum Unique Ergodicity  on graphs require there exist real orthonormal eigenbases where all sequences of eigenfunctions equidistribute.  As a byproduct, we also characterize the multiplicity of eigenvalues for circulant graphs of prime order.\\

This article is dedicated to Uzy Smilansky on the occasion of his 85th birthday.
\end{abstract}

\maketitle

\section{Introduction and Main Results}\label{sec intro}

Quantum Ergodicity (QE) was first identified as a property of the eigenfunctions of the Laplace-Beltrami operator on Riemannian manifolds \cite{S74, CdV85, Z87, GL93, ZZ96}.  When the geodesic flow is ergodic the probability density associated to eigenfunctions tends to the uniform measure in the semiclassical limit for any subsequence of eigenfunctions of density one.    Quantum ergodicity is a distinguishing feature of the quantum mechanics of a classically chaotic system, often referred to as quantum chaos.  Subsequently, quantum systems with a stronger form of QE, Quantum Unique Ergodicity (QUE), have been identified.  For a system with QUE the sequence of probability measures associated to any subsequence of eigenfunctions tends to the uniform measure.  Consequently, a system with QUE cannot exhibit scarring, where probability measures associated to a subsequence of eigenfunctions tend to a delta measure localized on an unstable periodic orbit.  QUE was conjectured by Rudnick and Sarnak \cite{RS94} for compact hyperbolic manifolds and first proven by Lindenstrauss on arithmetic surfaces \cite{L06}.

QE has been investigated on quantum graphs in a number of settings \cite{KMW03,BKW04,BKS07,WB15}.  Quantum graphs are metric graphs, with a self adjoint operator, typically the Laplace or Schr\"odinger operator, acting on functions defined on a set of intervals associated to the edges, see \cite{IntroQuantumGraphs, GS06, SpecGeomGraphs}. 
In the case of discrete graphs investigation of the distribution of eigenfunctions was pioneered on regular  graphs \cite{S07,DP12,BL13,AM15,AS19}.  For example, in \cite{AM15} Anatharaman and Le Mason establish QE for families of large regular expanders (sparse graphs with high connectivity), where the expander condition plays the role of the ergodicity assumption in QE results for manifolds.    The circulant graphs we consider are large regular graphs but they are not expanders as the adjacency matrix has eigenvalues that are arbitrarily close to the largest eigenvalue in the large graph limit, see section \ref{sec spectra}.  
QUE was proved for random regular graph models in \cite{BKY17}.  In the random graph model, equidistribution of the eigenfunctions holds for every sequence of eigenfunctions at the expense of holding for almost all sequences of graphs.  For Cayley graphs QE was investigated in \cite{NSSZ23,SSZ22}.

\begin{figure}[htb]
\centering
\begin{tikzpicture}[scale=0.8]
  \def\n{13}   
  \def\R{3}    

  \foreach \i in {0,...,12}
    \coordinate (v\i) at ({90 - 360*\i/\n}:\R);

  \foreach \i in {0,...,12} {
    \pgfmathtruncatemacro{\j}{mod(\i+2,\n)}
    \pgfmathtruncatemacro{\k}{mod(\i+3,\n)}
    \draw[thick] (v\i) -- (v\j);
    \draw[thick, blue!70!black] (v\i) -- (v\k);
  }

  \foreach \i in {0,...,12} {
    \fill (v\i) circle (2.5pt);
    \node at ({90 - 360*\i/\n}:\R+0.45) {\small $\i$};
  }
\end{tikzpicture}
\caption{The circulant graph $C_{13}(2, 3)$}\label{fig: circulant graph 13}
\end{figure}
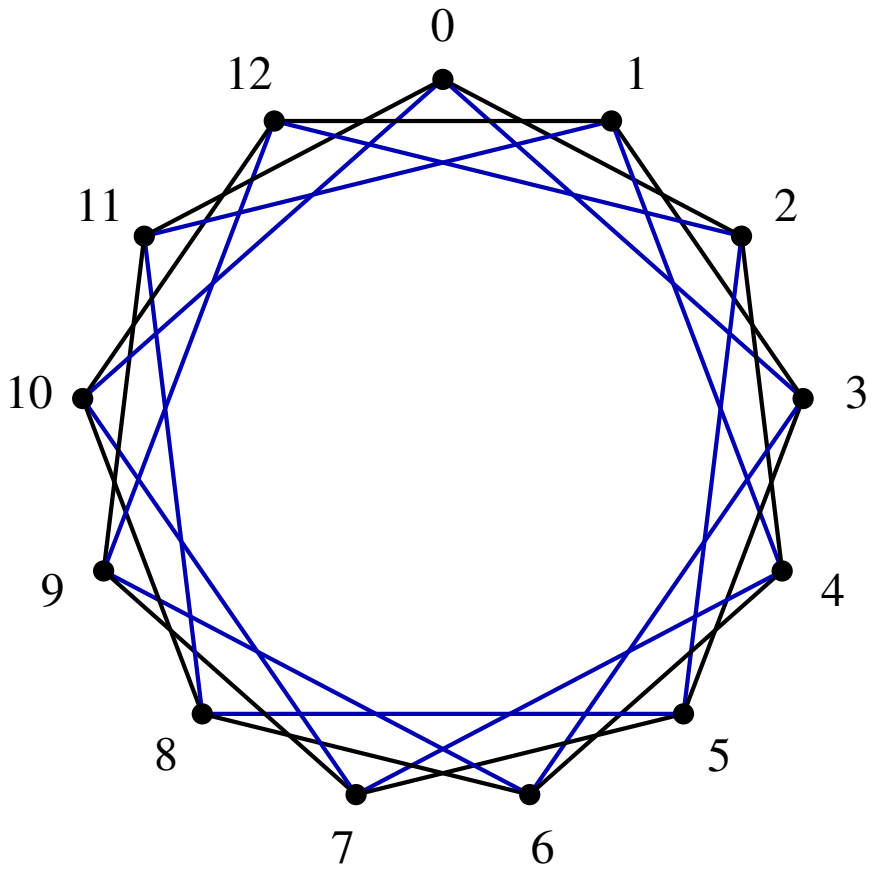

In this article we consider the distribution of eigenfunctions of the adjacency matrix of large circulant graphs.  A circulant graph is a Cayley graph of the cyclic group $\mathbb{Z}_n$ where $n$ is the size of the graph, see Fig. \ref{fig: circulant graph 13} for an example of a circulant graph.  The undirected Cayley graph is defined by a choice of $m$ generators $1\leq a_1<a_2<\dots< a_m\leq n/2$ with $a_j\in \mathbb{N}$, the \emph{jump sequence}.  This produces a $2m$-regular graph (or $2m-1$ if $a_m=n/2$), see section \ref{sec circulant}.  We examine families of circulant graphs $C_n(\mathbf{a})$ in the large graph limit where the jump sequence $\mathbf{a}=(a_1,\dots,a_m)$ is fixed.  
The distribution of the diameters of circulant graphs was investigated by Marklof and St\"ombergson \cite{MS13} and spectral properties of quantum circulant graphs were described in \cite{HS19} in the context of quantum chaology.  The number of periodic orbits on circulant graphs was evaluated in \cite{EHH??}.

Recently, Magee, Thomas and Zhao \cite{MTZ23} investigated a discrete form of QUE for the Cayley graphs of quasirandom groups. Their definition is formulated in terms of normalized eigenfunctions of the adjacency matrix.  They show that sequences of Cayley graphs of sufficiently quasirandom groups admit orthonormal eigenbases whose quantum probability measures are asymptotically equidistributed on suitably large vertex subsets.  An alternative proof avoiding representation theory has been obtained by Burq and Letrouit \cite{BL??}.
  In analogy with the semiclassical limit of quantum graphs 
 \cite{GS06}, they consider a sequence of graphs $\{ G_j\}$ where $G_j$ has a vertex set $V_j$ and $|V_j|\to \infty$.  For each graph the operator is the $|V_j| \times |V_j|$ adjacency matrix $A(G_j)$ which records the connectivity of the graph; $[A(G)]_{uv}$ is one if the vertices $u$ and $v$ are adjacent in $G$ and zero otherwise.
The adjacency matrix acts on functions in $\ell^2(V_j)$.  
A normalized vector $\psi \in \ell^2(V)$ with $||\psi||_{\ell^2}=1$ defines a probability measure, 
\begin{equation}
    \mu_\psi = \sum_{v\in V} |\psi(v)|^2 \delta_v \ .
\end{equation}
where $\delta_v$ is the unit measure on the vertex $v$.  

Let $\{S_j\}$ be a sequence of vertex sets $S_j\subset V_j$ with $|S_j|/|V_j|\to p$, so we can think of vertex sets that contain approximately a proportion $p$ of the graph. Also fix a sequence $\{\varphi_j\}$ where $\varphi_j$ is a normalized eigenfunction of $A(G_j)$.  Following \cite{MTZ23} we say \emph{Discrete Quantum Unique Ergodicity} (DQUE) holds for the pair of sequences $\{\varphi_j\}$ and $\{S_j\}$ if 
\begin{equation}
    y_j=\mu_{\varphi_j}(S_j) \to p \ ,
\end{equation}
i.e. the measure associated to vertex sets by eigenfunctions in the sequence is in proportion to the size of the sets. This parallels QUE when this property  holds for all sequences of vertex subsets of density $p$ and all sequences of eigenfunctions from a given sequence of bases.  
In \cite{MTZ23} the authors show there exist sequences of bases where DQUE holds for all sequences of vertex subsets and all sequences of basis vectors provided $p$ is sufficiently large and the graphs are sufficiently quasirandom. 
They prove this results for both real and complex eigenbases, although the proof is simpler when complex orthonormal eigenbases are allowed.

We show that this distinction is crucial for circulant graphs. The adjacency matrix of a circulant graph is a circulant matrix (where each row is a cyclic shift of the row above it) and consequently admits a complex eigenbasis whose eigenvectors have constant modulus. So the associated quantum probability measures are exactly uniform on a vertex set. In contrast, we prove that, for an increasing family of connected circulant graphs with fixed generators, no sequence of real orthonormal eigenbases exhibits DQUE. 


\begin{theorem}\label{thm: circulant graph no real DQUE}
Fix $\mathbf{a}$ and let $\{C_n(\mathbf{a}) \}_{n\in \mathcal{A}}$ be a sequence of $2m$-regular connected circulant graphs of increasing order, there does not exist a sequence $\{\mathcal B_n\}_{n\in\mathcal A}$, with $\mathcal B_n$ a real orthonormal basis of eigenvectors of $A(C_n(\mathbf{a}))$, for which
   $ \lim_{n\to\infty}y_n=p$
for every sequence of basis vectors and any sequence of vertex subsets 
$S_n\subseteq V(C_n(\mathbf{a}))$ such that
$    \lim_{n\to\infty} |S_n|/n=p$ with $p\in (0,1)-\{1/2\}$.
\end{theorem}

Thus, circulant graphs admit perfectly equidistributed complex orthonormal eigenbases but no sequence of real eigenbases satisfies DQUE for all sequences of vertex sets and basis vectors.  This disparity raises a basic question for a discrete formulation of quantum unique ergodicity on graphs: should QUE be defined through the existence of sequences real or complex orthonormal eigenbases? 

The existence of perfectly equidistributed eigenvectors of the adjacency matrix of all circulant graphs means that they could be considered the quintessential example of a graph with quantum unique ergodicity.  However, we would suggest that they should, rather, not be regarded as a class of graphs with quantum unique ergodicity, and that consequently the definition include the requirement that eigenbases of the adjacency matrix be real.  Having fixed a jump sequence defining a family of circulant graphs a large graph necessarily has large diameter and is not well connected. For example, circulant graphs do not have the expander property associated to sparse graphs with strong connectivity properties, see section \ref{sec spectra}.  Consequently, one would not expect a property like quantum unique ergodicity, and the better resolution, in our view, is to use a definition which excludes circulant graphs.




The article is laid out in the following manner.  In section \ref{sec circulant} we introduce circulant graphs.  In section \ref{sec spectra} we characterize the multiplicity of eigenvalues of the adjacency matrix of $2m$-regular circulant graphs.   Finally, in section \ref{sec DQUE} we investigate the DQUE property on circulant graphs and prove theorem \ref{thm: circulant graph no real DQUE}.

\section{Circulant Graphs}\label{sec circulant}

A \emph{graph} $G$ is a set of \emph{vertices} $V(G) = \{0, 1, \dots, n-1\}$ and a set of \emph{edges} $E(G)$ consisting of unordered pairs of vertices, see, for example, Fig. \ref{fig: circulant graph 13}. Let $u,v\in V(G)$, if $\{u, v\} \in E(G)$ we say $u$ and $v$ are adjacent, written $u \sim v$.  The \emph{degree} of a vertex $v$ is the number of vertices adjacent to $v$ and a graph is $k$-\emph{regular} if the degree of every vertex is $k$.  
A graph is \emph{simple} if it has no loops or multiple edges; so a vertex is not adjacent to itself and there is at most one edge between a pair of vertices.  Any graph can be made into a simple graph by introducing a dummy vertex of degree two on each loop and on each multiple edge.
A graph is \emph{connected} if every pair of vertices is connected by a path, a sequence of adjacent vertices.

For the purposes of this paper, we will be interested in the class of simple circulant graphs, which are the Cayley graphs of cyclic groups.
A \emph{circulant graph} $C_n(a_1, a_2, \dots, a_m)$, with $1 \leq a_1 <\dots <a_m  \leq n/2$, is a graph with $V = \{0, 1, \dots, n-1\}$, where $i \sim j$ for $i, j \in V$ if $i-j = \pm a_k \pmod n$ for some $k\in \{1 ,\dots , m\}$. We will also write $C_n(\mathbf{a})$ where $\mathbf{a} = (a_1, a_2, \dots, a_m)$ is the \emph{jump sequence}.
%
Fig. \ref{fig: circulant graph 13} shows the $4$-regular circulant graph $C_{13}(2, 3)$. Note that the graph in Fig. \ref{fig: circulant graph 13} is connected; in general a circulant graph is connected iff $\mathrm{gcd}(n, a_1, a_2, \dots, a_m) = 1$, see \cite{BT84}.  In section \ref{sec DQUE} it is useful to have the following equivalent characterization for a connected $2m$-regular circulant graph.

\begin{lemma}\label{lem:normalization-of-generators}
Suppose $C_n(\mathbf{a})$ is connected $2m$-regular circulant graph. 
Then there exist integers 
    $1\leq b_1<\cdots<b_m<n/2$ such that $\gcd(b_1,\ldots,b_m)=1$,
and $C_n(\mathbf{a}) \cong C_n(\mathbf{b})$.
\end{lemma}

\begin{proof}
Let $g=\gcd(a_1,\ldots,a_m)$, and $b_\ell=a_\ell / g$, for $\ell=1,\ldots,m$.
It follows that $\gcd(b_1,\ldots,b_m)=1$.
Since $C_n(\mathbf{a})$ is connected, $\gcd(n,a_1,\ldots,a_m)=1$ hence $\gcd(n,g)=1$, and $g$ has a multiplicative inverse $g^{-1}$ modulo $n$.
Define $T:V\bigl(C_n(\mathbf{a})\bigr)
        \rightarrow
        V\bigl(C_n(\mathbf{b})\bigr)$ where
\begin{equation}
        T(x)=g^{-1}x\pmod n \ .
\end{equation}
Since $g^{-1}$ is a unit modulo $n$, $T$ is a bijection. Two vertices $x$ and $y$ are adjacent in $C_n(\mathbf{a})$ iff
\begin{equation}\label{eq:original-adjacency-condition}
    x-y\equiv\pm a_\ell\pmod n
\end{equation}
for some $\ell$. 
Multiplying by $g^{-1}$, this holds iff
\begin{equation}\label{eq:normalized-adjacency-condition}
    T(x)-T(y)
    \equiv
    \pm g^{-1}a_\ell
    \equiv
    \pm b_\ell \pmod n \ .
\end{equation}
Thus $T$ is a graph isomorphism.
\end{proof}

%
If $G$ is a simple graph with $n$ vertices, the $n\times n$ \emph{adjacency matrix} $A(G)$ is a matrix where $A_{ij} = 1$ if $i\sim j$ and $A_{ij} = 0$ otherwise.
%
For the circulant graph $C_{13}(2, 3)$, shown in Fig. \ref{fig: circulant graph 13}, the adjacency matrix is
\begin{equation}\label{eq:adjmatrix13}
    A( C_{13}(2, 3)) = 
    \left(
\begin{array}{ccccccccccccc}
        0 & 0 & 1 & 1 & 0 & 0 & 0 & 0 & 0 & 0 & 1 & 1 & 0\\
        0 & 0 & 0 & 1 & 1 & 0 & 0 & 0 & 0 & 0 & 0 & 1 & 1\\
        1 & 0 & 0 & 0 & 1 & 1 & 0 & 0 & 0 & 0 & 0 & 0 & 1\\
        1 & 1 & 0 & 0 & 0 & 1 & 1 & 0 & 0 & 0 & 0 & 0 & 0\\
        0 & 1 & 1 & 0 & 0 & 0 & 1 & 1 & 0 & 0 & 0 & 0 & 0\\
        0 & 0 & 1 & 1 & 0 & 0 & 0 & 1 & 1 & 0 & 0 & 0 & 0\\
        0 & 0 & 0 & 1 & 1 & 0 & 0 & 0 & 1 & 1 & 0 & 0 & 0\\
        0 & 0 & 0 & 0 & 1 & 1 & 0 & 0 & 0 & 1 & 1 & 0 & 0\\
        0 & 0 & 0 & 0 & 0 & 1 & 1 & 0 & 0 & 0 & 1 & 1 & 0\\
        0 & 0 & 0 & 0 & 0 & 0 & 1 & 1 & 0 & 0 & 0 & 1 & 1\\
        1 & 0 & 0 & 0 & 0 & 0 & 0 & 1 & 1 & 0 & 0 & 0 & 1\\
        1 & 1 & 0 & 0 & 0 & 0 & 0 & 0 & 1 & 1 & 0 & 0 & 0\\
        0 & 1 & 1 & 0 & 0 & 0 & 0 & 0 & 0 & 1 & 1 & 0 & 0
\end{array}
\right) . 
\end{equation}
The adjacency matrix is symmetric, and the adjacency matrix of a circulant graph is a circulant matrix; each row of the matrix is obtained by rotating the elements of the previous row one place to the right. 

The discrete Laplacian of a graph is $L=D-A$ where $A$ is the adjacency matrix and $D$ is a diagonal matrix of the vertex degrees \cite{SGT}.  Consequently, for a $2m$-regular circulant graph $L=2m \UI_n -A$ is also a circulant matrix.   An eigenvector of $A$ with eigenvalue $\lambda$ is also an eigenvector of the Laplacian with eigenvalue $2m-\lambda$.  Consequently the results of sections \ref{sec spectra} and \ref{sec DQUE} on the multiplicity of the spectrum and equidistribution of eigenvectors apply equally to eigenvectors and eigenvalues of $L$.

\section{Spectra of Circulant Graphs}
\label{sec spectra}

We will be interested in the distribution of eigenvectors of the adjacency matrix.  
As the adjacency matrix is a circulant matrix the eigenvalues are  
\begin{equation}
    \lambda_j = \omega^{a_1j} + \omega^{-a_1j} + \omega^{a_2j} + \omega^{-a_2j} + ... + \omega^{a_mj} + \omega^{-a_m j} \ ,
\end{equation}
with $\omega=\ue^{\frac{2\pi \ui}{n} }$ for $j=0,\dots , n-1$ \cite{CirculantMatrices}.  So for a connected graph where $\mathrm{gcd}(n,\mathbf{a})=1$ we have a simple eigenvalue $\lambda_0=2m$. Then as $\lambda_j=\lambda_{n-j}$ all the eigenvalues except $\lambda_0$ (and $\lambda_{n/2}$ if $n$ is even) have a multiplicity of at least two.   

Notice also, that for $\mathbf{a}$ fixed,
\begin{equation}
    \lambda_j = 2 \sum_{l=1}^m \cos \left( \frac{2\pi a_l j}{n}\right)
\end{equation}
so there are eigenvalues $\lambda_j$ with $j\neq 0$ that are arbitrarily close to $\lambda_0=2m$ for $n$ large.  Hence, families of circulant graphs do not have the expander property, unlike the graph families considered in \cite{MTZ23}.

To determine the maximum multiplicity of the eigenvalues of the adjacency matrix we consider $2m$-regular circulant graphs $C_n(\mathbf{a})$ with $n$ prime.

\begin{proposition}\label{prop: generalized spec multiplicity}
Let $n$ be an odd prime, and $C_n(\mathbf{a})$ a connected $2m$-regular circulant graph.
For $s=1,\ldots,m$, 
let $\sigma_s$ denote the $s$-th elementary symmetric polynomial. 
Then $\lambda_0=2m$ is simple, and, for any 
    $j,k\in\{1,\ldots,n-1\}$ we have 
    $\lambda_j=\lambda_k$ iff 
\begin{equation}
    \bigl(j^{2s}-k^{2s}\bigr)
    \sigma_s(a_1^2,\ldots,a_m^2)
    =0\pmod n
\end{equation}
for every $s=1,\ldots,m$.
In particular, if
    $n\nmid a_1^2+\cdots+a_m^2$,
then every nontrivial eigenvalue has multiplicity two. 
\end{proposition}

\begin{proof}

Define two sets, 
\begin{align}
    A&=\{\pm a_1,\ldots,\pm a_m\}
    \subseteq\mathbb{F}_n^\times \ ,\\
    B&
    =\{a_1^2,\ldots,a_m^2\}
    \subseteq\mathbb{F}_n^\times \ .
\end{align}
As $n$ is prime,
$\{\omega^{\pm a_1j},\ldots,\omega^{\pm a_mj}\}$ and
$\{\omega^{\pm a_1k},\ldots,\omega^{\pm a_mk}\}$ are two sets of
primitive $n$-th roots of unity. The primitive $n$-th roots
$\omega,\ldots,\omega^{n-1}$ are linearly independent over
$\mathbb{Q}$ \cite{Washington}. 
Hence,
    $\lambda_j=\lambda_k$ iff
    $jA=kA$,
or equivalently,
    $rA=A$, where $r=jk^{-1}$.

Clearly, $rA=A$ implies $r^2B=B$. Conversely, suppose that
$r^2B=B$. For any $a\in A$, we have $a^2\in B$, and hence
$r^2a^2\in B$. Hence there exists $a'\in A$ such that
$r^2a^2=a'^2$, and $(ra-a')(ra+a')=0$.
It follows that $ra=a'$ or $ra=-a'$, so 
$rA\subseteq A$. Since multiplication by $r\neq0$ is a bijection,
$|rA|=|A|$, and $rA=A$. Therefore,
$\lambda_j=\lambda_k$ iff $r^2B=B$.

We characterize the condition $r^2B=B$ using elementary
symmetric polynomials. Define two polynomials in $\mathbb{F}_n[x]$,
\begin{align}
    F(x)&=\prod_{\ell=1}^m(x-a_\ell^2) \ , \\
    G(x)&=\prod_{\ell=1}^m(x-r^2a_\ell^2) \ .
\end{align}
The roots of $F$ are the elements of $B$,
whereas the roots of $G$ are the elements of $r^2B$. 
Since $F$ and $G$ are monic polynomials of degree $m$, it follows that $r^2B=B$ iff $F(x)=G(x)$.

For $s=1,\ldots,m$, we write the $s$-th elementary symmetric
polynomial in $a_1^2,\ldots,a_m^2$ as
$\sigma_s=\sigma_s(a_1^2,\ldots,a_m^2)$.
Expanding,
\begin{equation}
    F(x)
    = x^m-\sigma_1x^{m-1}+\sigma_2x^{m-2} -\cdots+(-1)^m\sigma_m \ .
\end{equation}
Moreover,
    $\sigma_s(r^2a_1^2,\ldots,r^2a_m^2)
    = r^{2s}\sigma_s$,
and hence
\begin{equation}
    G(x)
    = x^m-r^2\sigma_1x^{m-1}+r^4\sigma_2x^{m-2} -\cdots+(-1)^m r^{2m}\sigma_m \ .
\end{equation}
We see that $F(x)=G(x)$ is equivalent to
\begin{equation}
    (r^{2s}-1)\sigma_s=0
\end{equation}
in $\mathbb{F}_n$ for $s=1,\ldots,m$.
Recalling that $r=jk^{-1}$, we have
\begin{equation}
    r^{2s}-1 = (j^{2s}-k^{2s})k^{-2s}.
\end{equation}
Since $k\neq0$, the element $k^{2s}$ is invertible in
$\mathbb{F}_n$. Therefore, $\lambda_j=\lambda_k$ iff
\begin{equation}\label{eq:sym poly characterization}
    (j^{2s}-k^{2s})\sigma_s(a_1^2,\ldots,a_m^2)
    =0\pmod n
\end{equation}
for $s=1,\ldots,m $.

Suppose now that $n\nmid a_1^2+\cdots+a_m^2$.
Since $ \sigma_1(a_1^2,\ldots,a_m^2) = a_1^2+\cdots+a_m^2 $,
we have $\sigma_1\neq0$ in $\mathbb{F}_n$. 
Taking $s=1$ in equation~(\ref{eq:sym poly characterization}),
$\lambda_j=\lambda_k$ implies $j^2-k^2=0$, 
and hence $j=\pm k$. 
Conversely, $\lambda_j=\lambda_{n-j}$ always holds.
Therefore, $\lambda_j=\lambda_k$ is equivalent to
$j\equiv\pm k\pmod n$. Since $n$ is odd, $j\neq-j$ for every
nonzero $j\in\mathbb{F}_n$. Hence every eigenvalue except
$\lambda_0$ has a multiplicity of exactly two.
\end{proof}


\subsection{4-Regular Circulant Graphs}
As an example of the previous proposition consider $4$-regular circulant graphs. The elementary symmetric polynomials in $a_1^2$ and $a_2^2$ are
\begin{align}
    \sigma_1(a_1^2,a_2^2)&=a_1^2+a_2^2 \ ,\\
    \sigma_2(a_1^2,a_2^2)&=a_1^2a_2^2 \ .
\end{align}
So the conditions of proposition~\ref{prop: generalized spec multiplicity} are
\begin{align}
    (j^2-k^2)(a_1^2+a_2^2)&= 0\pmod n\ , \label{eq:4reg cond 1}  \\ 
    (j^4-k^4)a_1^2a_2^2&= 0\pmod n\ . \label{eq:4reg cond 2}
\end{align}
Since $a_1$ and $a_2$ are nonzero in $\mathbb{F}_n$, we have
$a_1^2a_2^2\neq0$ and hence equation (\ref{eq:4reg cond 2}) is equivalent to $j^4=k^4$, or
\begin{equation}
    (j^2-k^2)(j^2+k^2)=0 \ .\label{eq:4reg cond 2b}
\end{equation}


Suppose $n\mid a_1^2+a_2^2$. Equation (\ref{eq:4reg cond 1}) is satisfied, and from (\ref{eq:4reg cond 2b}),
$\lambda_j=\lambda_k$ iff, 
\begin{equation}
    j=\pm k\pmod n
    \quad \text{or} \quad
    j^2+k^2=0\pmod n.
\end{equation}
In particular, for $j\neq k$, we have $\lambda_j=\lambda_k$ iff $n\mid j+k$ or $n\mid j^2+k^2$.

\section{Discrete Quantum Unique Ergodicity}\label{sec DQUE}


The standard formula \cite{CirculantMatrices} for eigenvectors of an $n\times n$ circulant matrix is,
   \begin{equation}
        \mathbf{v}_j = \frac{1}{\sqrt{n}} (1, \omega^j, \omega^{2j}, \dots, \omega^{(n-1)j})
    \end{equation}
    with $j = 0, 1, ..., n-1$, and $\mathcal{B}_n=\{\mathbf{v}_0,\dots, \mathbf{v}_{n-1}\}$ is an orthonormal basis of eigenvectors of $A(C_n (\mathbf{a}))$,  and for $S_n \subset V_n$,
    \begin{equation}
         y_n = \sum_{i \in S_n} \left| [\mathbf{v}_j]_i\right|^2 = \frac{|S_n|}{n} \ .
    \end{equation}
Consequently, for any increasing sequence of circulant graphs $\{C_n(\mathbf{a}) \}_{n\in \mathcal{A}}$ 
there  exists a sequence 
$\{\mathcal{B}_n\}_{n\in \mathcal{A}}$, with $\mathcal{B}_n$ an orthonormal basis of eigenvectors of $A(C_n(\mathbf{a}))$, where $\lim_{n\to \infty } y_n = p$
for any sequence of vertex subsets $S_n\subset \mathcal{V}(C_n(\mathbf{a}))$ such that $\lim_{n\to \infty} |S_n|/n =p$.
For comparison, in  \cite{BL??} the authors prove a general bound for elements of eigenvectors of the adjacency matrix of vertex transitive graphs, $|\psi (v) |\leq \sqrt{M}/n$ where $M$ is the maximum degeneracy of the eigenvalues, remark 3.1.
In section \ref{sec spectra}, we showed that for sequences of $2m$-regular circulant graphs of prime order the maximum multiplicity of eigenvalues of the adjacency matrix is two.

We will now turn to the main topic and consider the DQUE property with the additional requirement that the orthonormal bases of eigenvectors of the adjacency matrix are real.
We show that families of circulant graphs of increasing order do not have real eigenbases which exhibit DQUE, which proves theorem 
\ref{thm: circulant graph no real DQUE}. 

As a prelude we construct general real orthonormal bases for the eigenfunctions of $A(C_n(\mathbf{a}))$. 
The eigenvalue $\lambda_0=2m$ has a real eigenvector $\mathbf{v}_0 = \frac{1}{\sqrt{n}}(1, \dots, 1)$.  
For a $2m$-regular graph the other eigenvalues all have a multiplicity of at least two as $\lambda_j=\lambda_{n-j}$ for $j = 1, 2, \dots, \lfloor (n-1)/2\rfloor $. 
We first define a real orthonormal basis of eigenvectors of the adjacency matrix. 
For $j = 1, 2, \dots, \lfloor (n-1)/2 \rfloor$ let,
\begin{align}
    \mathbf{c}_j &= \frac{1}{\sqrt{2}}(\mathbf{v}_j + \mathbf{v}_{n-j}) \ , \\
    \mathbf{s}_j &= \frac{1}{\sqrt{2}i}(\mathbf{v}_j - \mathbf{v}_{n-j}) \ .
\end{align}
Notice, 
\begin{align}
    \mathbf{c}_j 
    &= \sqrt{\frac{2}{n}}\left(1, \cos\left(\frac{2\pi j}{n}\right), \cos\left(\frac{4\pi j}{n}\right), \dots , \cos\left(\frac{2(n-1)\pi j}{n}\right)\right) \ , \\
    \mathbf{s}_j 
    &= \sqrt{\frac{2}{n}}\left(0, \sin\left(\frac{2\pi j}{n}\right), \sin\left(\frac{4\pi j}{n}\right), \dots, \sin\left(\frac{2(n-1)\pi j}{n}\right)\right) \ .
\end{align}
The set of eigenvectors 
$ \left\{\mathbf{v}_0, \mathbf{c}_1, \mathbf{s}_1, \dots, \mathbf{c}_{\frac{n-1}{2}}, \mathbf{s}_{\frac{n-1}{2}}\right\}$ or 
$ \left\{\mathbf{v}_0, \mathbf{c}_1, \mathbf{s}_1, \dots, \mathbf{c}_{\frac{n-1}{2}}, \mathbf{s}_{\frac{n-1}{2}}, \mathbf{v}_{\frac{n}{2}} \right\}$
is a real orthonormal basis for the eigenspace of $A(C_n(\mathbf{a}))$ if $n$ is odd or even respectively.

If eigenvalues of $A(C_n(\mathbf{a}))$ have a maximum multiplicity of two 
we can define a generic real orthonormal eigenvector basis.
Fix $\bm{\theta}_n=(\theta_1,\dots, \theta_{\lfloor(n-1)/2\rfloor})$ with $0 \leq \theta_j \leq \pi/2$, and let
\begin{align}
    \mathbf{c}_j' &= \cos \theta_j \, \mathbf{c}_j + \sin \theta_j  \, \mathbf{s}_j \ , \\
    \mathbf{s}_j' &= -\sin \theta_j \, \mathbf{c}_j + \cos \theta_j  \,\mathbf{s}_j \ .
\end{align}
The set $\mathcal{B}_n (\bm{\theta}_n)$ where the pairs $\mathbf{c}_j$ and $\mathbf{s}_j$ are replaced with $\mathbf{c}_j'$ and $\mathbf{s}_j'$
is a real orthonormal basis of eigenvectors of $A(C_n(\mathbf{a}))$. 


\begin{proposition}\label{propn:general real bases}
  Let $C_n(\mathbf{a})$ be a $2m$-regular connected circulant graph.  If the eigenvalues of $A(C_n(\mathbf{a}))$ have maximum multiplicity two then every real orthonormal basis of $A(C_n(\mathbf{a}))$ has the form $\mathcal{B}_n (\bm{\theta}_n)$ for some $\bm{\theta}_n \in [0, \pi/2]^{\lfloor(n-1)/2\rfloor}$.
\end{proposition}

\begin{proof}
    Let
     $V_j$ be the subspace of $\mathbb{R}^n$ spanned by $\{\mathbf{c}_j, \mathbf{s}_j\}$, and note that $\lambda_{n/2}\neq \lambda_0$. 
    A real orthonormal eigenvector basis of $V_j$ has the form $\{\mathbf{u}_j, \mathbf{w}_j\}$ 
    with
    \begin{align}
        \mathbf{u}_j 
        &= \alpha_j \mathbf{c}_j + \beta_j \mathbf{s}_j\\
        \mathbf{w}_j 
        &= \gamma_j \mathbf{c}_j + \delta_j \mathbf{s}_j 
    \end{align}
    for some $\alpha_j, \beta_j, \gamma_j, \delta_j \in \mathbb{R}$. 
    Since $|\mathbf{u}_j| = |\mathbf{w}_j| = 1$, we have $\alpha_j=\cos \theta_{j}$ and $\beta_j= \sin \theta_j$ for $\theta_j\in [0,\pi/2]$ and $\gamma_j = \cos \phi_j$ and $\delta_j = \sin \phi_j$ for $\phi_j\in [0,\pi]$. 
    Since $\mathbf{u}_j \cdot \mathbf{w}_j = 0$, we see $\cos(\theta_j - \phi_j)=0$. 
    Hence $\gamma_j = -\sin \theta_j$ and $\delta_j = \cos \theta_j$.
\end{proof}



Finally, we prove the main result, that circulant graphs do not admit sequences of real orthogonal eigenbases of the adjacency matrix which exhibit the quantum unique ergodicity, which is theorem \ref{thm: circulant graph no real DQUE} in the introduction.  
\begin{proof}
By Lemma~\ref{lem:normalization-of-generators}, and since the DQUE property is
invariant under graph isomorphisms, we may assume, without loss of
generality, that $\gcd(\mathbf{a})=1$.
Define
\begin{equation}\label{eq:arbitrary-order-dispersion-function}
    F(x) = 2\sum_{\ell=1}^m\cos(a_\ell x)\ ,
\end{equation}
so the eigenvalues of $A(C_n(\mathbf{a}))$ are
\begin{equation}\label{eq:arbitrary-order-eigenvalues}
    \lambda_j
    = F\left(\frac{2\pi j}{n}\right)\ ,
    \qquad
    j=0,\ldots,n-1 \ .
\end{equation}

We have $F(x)\leq 2m$ and equality holds iff $a_\ell x\in2\pi\mathbb Z$ for every $\ell$. 
As  $\gcd(\mathbf{a})=1$ B\'ezout's identity implies this is equivalent to $x\in2\pi\mathbb Z$. 
Thus    $F(x)=2m$ iff $x\in 2\pi\mathbb{Z}$.   Furthermore $F'(0)=0$, and
\begin{equation}\label{eq:arbitrary-order-dispersion-derivatives}
    F''(0)=-2\sum_{\ell=1}^m a_\ell^2<0 \ .
\end{equation}
Hence there exists $\epsilon\in(0,\pi)$ such that $F$ is strictly
decreasing on $(0,\epsilon)$. 
As $F(x)<2m$ for $x\in (0,2\pi)$ we have,
\begin{equation}\label{eq:arbitrary-order-interior-maximum}
    M= \max_{x\in[\epsilon,\,2\pi-\epsilon]}F(x)
    <2m \ .
\end{equation}
Since $\lim_{n\to\infty}F(2\pi/n)=2m$, for $n$ sufficiently large,
\begin{equation}\label{eq:arbitrary-order-large-n}
    \frac{2\pi}{n}<\epsilon
    \qquad\text{and}\qquad
    F\left(\frac{2\pi}{n}\right)>M \ .
\end{equation}

Suppose that $\lambda_j=\lambda_1$. 
By \eqref{eq:arbitrary-order-eigenvalues} and \eqref{eq:arbitrary-order-large-n},
\begin{equation}\label{eq:arbitrary-order-eigenvalue-equality}
    F\left(\frac{2\pi j}{n}\right)
    = F\left(\frac{2\pi}{n}\right)
    >M.
\end{equation}
It follows that $2\pi j/n$ lies either in $(0,\epsilon)$ or in
$(2\pi-\epsilon,2\pi)$. 
In the first case, the strict monotonicity of $F$ requires $j=1$. 
In the second case, $2\pi(n-j)/n\in(0,\epsilon)$, and the symmetry $F(2\pi-x)=F(x)$ gives $j=n-1$. 
Therefore, for all sufficiently large $n$,
$\lambda_1$ has multiplicity two.

Assuming $n$ is large enough so that $\lambda_1$ has multiplicity two, let
\begin{equation}\label{eq:arbitrary-order-lambda-one-eigenspace}
    V_1= \operatorname{span}_{\mathbb R}\{\mathbf{c}_1,\mathbf{s}_1\}
\end{equation}
be the eigenspace corresponding to $\lambda_1$. 
Every real orthonormal eigenbasis $\mathcal B_n$ contains an orthonormal basis of $V_1$. 
Choose one of these basis vectors and denote it by $\phi_n$.
Since $\phi_n$ is a unit vector in $V_1$, there exists $\theta_n\in[0,2\pi)$ such that
\begin{equation}\label{eq:arbitrary-order-shifted-eigenvector}
    \phi_n(k)
    = \sqrt{\frac{2}{n}} \sin\left(\frac{2\pi(k-t_n)}{n}\right) \ ,
\end{equation}
%
where $t_n=n\theta_n/2\pi$.

Fix $p\in(0,1)\setminus\{1/2\}$ and define
\begin{equation}\label{eq:arbitrary-order-vertex-subsets}
    S_n=
    \left\{
    \left\lceil t_n-\frac{np}{2}\right\rceil,
    \left\lceil t_n-\frac{np}{2}\right\rceil+1,
    \ldots,
    \left\lfloor t_n+\frac{np}{2}\right\rfloor
    \right\},
\end{equation}
where the vertex labels are interpreted modulo $n$. 
Since $p<1$, these integers represent distinct vertices, and
\begin{equation}\label{eq:arbitrary-order-constructed-density}
    \lim_{n\to\infty}\frac{|S_n|}{n}=p \ .
\end{equation}

The mass of $\phi_n$ on $S_n$ is,
\begin{equation}\label{eq:arbitrary-order-eigenvector-mass}
    y_n
    = \sum_{k\in S_n}|\phi_n(k)|^2
    = \frac{2}{n} \sum_{k\in S_n} \sin^2\left(\frac{2\pi(k-t_n)}{n}\right)\ .
\end{equation}
As $k$ ranges over the consecutive integers in $S_n$, the points $(k-t_n)/n$ have spacing $1/n$, and their endpoints converge to $-p/2$ and $p/2$. Thus
\begin{equation}\label{eq:arbitrary-order-mass-limit}
        \lim_{n\to\infty}y_n
        = 2\int_{-p/2}^{p/2}\sin^2(2\pi x)\,dx
        = p-\frac{\sin(2\pi p)}{2\pi} \ .
\end{equation}
Since $p\in(0,1)\setminus\{1/2\}$, the limit in \eqref{eq:arbitrary-order-mass-limit} is not equal to $p$. 
Together with \eqref{eq:arbitrary-order-constructed-density}, this shows that $\{\mathcal B_n\}_{n\in\mathcal A}$ does not exhibit DQUE.
\end{proof}
From the proof of theorem \ref{thm: circulant graph no real DQUE} we observe that the DQUE property does not hold even for a sequence of vertex sets that contains the vast majority of each of the graphs, i.e. where $p$ is close to $1$.    

\section{Concluding Remarks}\label{sec conclusions}

In this article we investigated the DQUE property on families of circulant graphs.  This example has a number of unusual features.  Circulant graphs are not expanders (sparse yet well connected graphs, a property that can fill the role played by ergodicity in a proof of QE \cite{AM15}, so they might be expected not to exhibit eigenfunction equidistribution. 
 However, contrary to such an expectation, as the adjacency matrix is a circulant matrix, it is well known that they possess orthonormal eigenvector bases whose elements are all perfectly equidistributed over the graph.  

 On the other hand, while recent results \cite{MTZ23, BL??} for eigenfunction equidistribution on the Cayley graphs of quasirandom groups also hold for real orthonormal eigenfunction bases, we see that this is not the case for circulant graph families.  We determine that there do not exist real orthonormal eigenfunction bases where all sequences of eigenfunctions and vertex sets have the DQUE property.  

So circulant graphs provide a quixotic model of eigenfunction equidistribution.  Possessing both perfectly equidistributed eigenfunctions in the absence of a well connected graph and discrete quantum unique ergodicity for orthonormal eigenfunction bases without discrete quantum unique ergodicity for real orthonormal bases.  
This leads us back to the question, do circulant graphs exhibit quantum unique ergodicity?  According to the notions introduced in \cite{MTZ23, BL??} they do, but as families of graphs that are poorly connected in the semiclassical limit of large graphs, they probably should not.  The resolution we suggest is that a notion DQUE requires the restriction to sequences of real eigenbases.  In which case, as we demonstrated, circulant graphs would not be considered quantum unique ergodic even though, counterintuitively, they have eigenvectors which are well known to perfectly equidistribute.  

\begin{acknowledgments}
JH would like to thank Cyril Letrouit and  Maricela Ramirez for helpful comments.
CP would like to thank the Baylor Honors Program where research for her honors thesis initiated this work.
\end{acknowledgments}

\section*{Author Declarations}

\section*{Conflict of Interest Statement}

\noindent The authors have no conflicts to disclose.

\section*{Data Availability Statement}

\noindent Data sharing is not applicable to this article as no new data were created or analyzed in this study.

\section*{References}

\nocite{*}

\bibliography{jmh-bibliography}

\end{document}